\documentclass{birkjour_t2}
\usepackage{amssymb}
\usepackage[hidelinks]{hyperref}
\newtheorem{theorem}{Theorem}
\newtheorem{lemma}[theorem]{Lemma}
\newtheorem{proposition}[theorem]{Proposition}
\newtheorem{corollary}[theorem]{Corollary}
\newcommand{\R}{\mathbb R}
\newcommand{\T}{\mathsf T}
\title[Static output feedback in dimension twelve]{Failure of static output feedback stabilization in dimension twelve with three inputs and four outputs}
\author{Zeping Hao}
\date{}
\begin{document}
\begin{abstract}
Can a real static output gain stabilize a generic linear system when the number of gain entries equals the state dimension? We answer this question negatively for twelve states, three inputs and four outputs. We construct a rational system and an open neighborhood in the full space of system triples such that every real gain leaves at least one closed-loop eigenvalue with real part greater than one. The same conclusion holds with inputs and outputs interchanged. The proof uses the maximal minors of a three-row polynomial matrix of degree four. An integer combination of quadratic relations among these minors yields a positive definite matrix of order thirty-five. This certificate gives a uniform lower bound on a vector of twelve polynomial coefficients. Reversing the coefficients and translating the spectral parameter then forces a root into the right half-plane. We establish robustness by including limits of feedback graphs with singular projection onto the input coordinates. All certificate data are printed in the appendix and can be checked using integer arithmetic alone.
\end{abstract}
\maketitle
\section{The critical dimension}
Consider a real continuous-time system
\[
 \dot x=Ax+Bu,\qquad y=Cx,\qquad u=Ky.
\]
With $p$ inputs and $m$ outputs, the static gain has $mp$ real entries. When $n=mp$, there are as many free parameters as nonleading coefficients of the monic characteristic polynomial. This count does not decide whether the attainable polynomials include a Hurwitz polynomial. We call a system stabilizable here if some real constant $K$ makes every eigenvalue of $A+BKC$ have negative real part.

Byrnes and Anderson \cite{ba} studied generic stabilizability and its relation to pole assignment. Eremenko and Gabrielov \cite{eg} proved failure of generic real pole assignment when both channel counts are even. Missing some target polynomials is compatible with attaining a stable one. Eremenko's classification problem asks when stabilizable triples are dense at the critical dimension.\footnote{A. Eremenko, \emph{Stabilizability by static output feedback}, problem note, 3 October 2026, \url{https://www.math.purdue.edu/~eremenko/dvi/gpolep.pdf}.}

Ferudun's preprint\footnote{A. Ferudun, \emph{Open Sets of Linear Systems with $n=mp$ That Are Not Stabilizable by Static Output Feedback: New Cases of a Problem of Eremenko}, 3 October 2026, Table 1, Proposition 2.3 and Lemma 3.1, \url{https://eulersolve.org/papers/amr-036-0044/paper.pdf}.} gives quadratic certificates for the unordered pairs $(2,4)$, $(2,5)$ and $(3,3)$. Its family $(4,p)$ requires even $p$, and Table 1 lists $(3,4)$ as open. We use the same Pl\"ucker relation criterion. Our contribution is an explicit certificate for this pair, together with a quantitative passage from the certificate to a state-space realization. The construction below proves the required implication directly.

Write $\alpha(F)=\max\{\operatorname{Re}s:s\in\sigma(F)\}$ and give
\[
 \mathcal S=\R^{12\times12}\times\R^{12\times3}\times\R^{4\times12}
\]
its usual Euclidean topology.
\begin{theorem}\label{main}
There are a rational triple $\Sigma_0\in\mathcal S$ and an open neighborhood $\mathcal U$ of $\Sigma_0$ in $\mathcal S$ such that
\[
 \alpha(A+BKC)>1\qquad ((A,B,C)\in\mathcal U,\ K\in\R^{3\times4}).
\]
The conclusion also holds for four inputs and three outputs.
\end{theorem}
The order of the quantifiers matters. Continuity of the eigenvalues for a fixed gain gives a neighborhood that may shrink as the gain grows. We instead prove a bound for a compact family of determinants that contains all closed-loop polynomials up to nonzero scalar factors.

\section{An integer certificate for the lower coefficients}
Index columns by $E=\{0,\ldots,6\}$ and order the three-element subsets $T$ lexicographically. For $X\in\R^{7\times3}$ let $w_T(X)=\det X_{T,:}$, taking rows in increasing order. Call $w\in\R^{35}$ decomposable if $w=w(X)$ for some $X$. For instance, replacing $X$ by $XG$ multiplies all coordinates by $\det G$. The vector is nonzero precisely when $X$ has rank three.

Let $V(z)=\sum_{i=0}^4 V_i z^i$ have the integer coefficients of Appendix~\ref{data}. Define the row $M_k$ by $(M_k)_T=[z^k]\det V(z)_{:,T}$ and stack $M_0,\ldots,M_{11}$ in that order to form $D$. By Cauchy--Binet,
\begin{equation}\label{cb}
 \det(V(z)X)=p_{w(X)}(z),\qquad p_w(z)=\sum_{k=0}^{12}(M_kw)z^k.
\end{equation}
Thus $Dw=0$ would leave only the term of degree twelve, possibly with zero coefficient. The next bound excludes both possibilities.

Extend subscripts on $w$ by alternation, with repeated indices giving zero. For increasing tuples $I$ of length two and $J=(j_0,j_1,j_2,j_3)$ define
\[
 R_{I,J}(w)=\sum_{a=0}^3(-1)^a w_{I,j_a}w_{J\setminus\{j_a\}}.
\]
For a decomposable $w$, the four rows of $X$ indexed by $J$ sum to zero when weighted by their signed complementary minors. This follows by expanding a determinant with a repeated column. Taking the determinant with the two rows indexed by $I$ proves $R_{I,J}(w)=0$.

Use the multipliers and ordering in Appendix~\ref{data} to define the unique symmetric matrix $Q$ by
\[
 w^\T Qw=2\sum_{I,J}\lambda_{I,J}R_{I,J}(w).
\]
For a term $b w_T w_U$ in the sum before multiplication by two, add $b$ to each of $Q_{TU}$ and $Q_{UT}$. This convention fixes the normalization.
\begin{proposition}\label{cert}
The integer matrix $H=2D^\T D+2Q-I_{35}$ is positive definite. In particular, every nonzero decomposable $w$ satisfies
\begin{equation}\label{bound}
 \|Dw\|_2>\|w\|_2/\sqrt{2}.
\end{equation}
\end{proposition}
\begin{proof}
We detail the finite computation. In the following formula $T=(t_1,t_2,t_3)$, and the row indices of each block start at one:
\[
 (M_k)_T=\sum_{\pi\in S_3}\operatorname{sgn}(\pi)
 \sum_{\substack{0\le h_1,h_2,h_3\le4\\ h_1+h_2+h_3=k}}
 \prod_{i=1}^3(V_{h_i})_{i,t_{\pi(i)}}.
\]
For example, column $T=(0,1,2)$ gives $-1989162$ at $k=0$ and $-4893720$ at $k=12$. Starting with $H$, run the fraction-free elimination of Bareiss \cite{bareiss}. Here the matrix indices start at one and the update uses the old pivot row and column.
\begin{verbatim}
A = H; d = 1
for k = 1,...,35:
    a = A[k,k]; require a > 0
    for i,j = k+1,...,35:
        b = a*A[i,j] - A[i,k]*A[k,j]
        require d divides b
        A[i,j] = b/d
    d = a
\end{verbatim}
All divisions are exact and all 35 sign tests are positive. The first pivot is $336559001699807$. The last pivot reduced modulo $1000000007$ is $642150018$; this residue serves only as a check on transcription. The signs are tested before modular reduction. By the bordered determinant identity, the active entries at step $k$ are the minors obtained by bordering the leading block of order $k-1$ with row $i$ and column $j$. In particular the pivots are precisely the leading principal minors. Sylvester's criterion gives $H\succ0$. Evaluating $w^\T H w$ on the decomposable cone eliminates $Q$ and proves \eqref{bound}.
\end{proof}

\section{A uniform translation and a rational realization}
The certificate separates the lower coefficients from zero. Reversing the polynomial makes them the coefficients of the positive powers, so a bound on the constant coefficient controls the distance to a root.
\begin{lemma}\label{root}
Put $R=10^{13}$ and define
\[
 q_w(s)=\sum_{k=0}^{12}(M_kw)(s-R)^{12-k}.
\]
For every nonzero decomposable $w$, this is a nonzero polynomial with a finite zero in $|s-R|<R-1$.
\end{lemma}
\begin{proof}
Normalize $\|w\|_2=1$. By \eqref{bound}, $q_w$ has positive degree. Its constant term in $t=s-R$ is $c=M_{12}w$. Each entry of $M_{12}$ is a determinant of three columns of $V_4$. The entries of $V_4$ are bounded in modulus by 218, so $|c|\le\sqrt{35}\,6\cdot218^3<36\cdot218^3$. If $c=0$, take $s=R$. Otherwise, if all roots had distance at least $L=R-1$ from $R$, we could write
\[
 q_w(R+t)=c\prod_{j=1}^d(1-t/t_j),\quad |t_j|\ge L,\quad 1\le d\le12.
\]
The sum of the absolute values of its nonconstant coefficients would give
\[
 \|Dw\|_2\le |c|\sum_{j=1}^d\binom dj L^{-j}
 \le \frac{36\cdot218^3(2^{12}-1)}{10^{13}-1}<\frac12,
\]
contrary to \eqref{bound}. This also treats loss of degree at the leading end.
\end{proof}

Write $V_0=[E_0\ F_0]$ with $E_0$ square. Proposition~\ref{cert}'s first minor calculation gives $\det E_0\ne0$. Define
\[
 S=\begin{pmatrix}E_0^{-1}&-E_0^{-1}F_0\\0&I_4\end{pmatrix},\qquad
 W(s)=\sum_{i=0}^4 V_i(s-R)^{4-i}.
\]
Since $V_0 S=[I_3\ 0]$, the following identities determine rational matrices $P_j$ of size $3\times3$ and $N_j$ of size $4\times3$:
\begin{align*}
 W(s)S&=[P(s)^\T\ \ {-N(s)^\T}],\\
 P(s)&=s^4I_3+\sum_{j=0}^3 P_j s^j,\qquad N(s)=\sum_{j=0}^3 N_j s^j.
\end{align*}
Take the triple $\Sigma_0=(A_0,B_0,C_0)$ given by
\[
 A_0=\begin{pmatrix}0&I&0&0\\0&0&I&0\\0&0&0&I\\-P_0&-P_1&-P_2&-P_3\end{pmatrix},\quad
 B_0=\begin{pmatrix}0\\0\\0\\I\end{pmatrix},\quad
 C_0=[N_0\ N_1\ N_2\ N_3],
\]
where $I=I_3$. The first three block rows of the characteristic matrix impose $x_{j+1}=s x_j$ for $0\le j<3$. Eliminating these three variables uses only constant invertible pivots $-I_3$. The remaining block is $P(s)-KN(s)$; the constant determinant factor is one since both polynomials are monic. Hence
\begin{equation}\label{graph}
 \det(sI_{12}-A_0-B_0KC_0)=\det(P(s)-KN(s))
 =\det\left(W(s)S\begin{pmatrix}I_3\\K^\T\end{pmatrix}\right).
\end{equation}
By \eqref{cb}, $\det(W(s)Z)=q_{w(Z)}(s)$ for any $7\times3$ matrix $Z$: substitute $z=1/(s-R)$ and multiply by $(s-R)^{12}$. This polynomial identity extends to $s=R$.

\section{Perturbing the plant without bounding the gain}
For $X=\binom{U}{L}$ with $U\in\R^{3\times3}$ and $L\in\R^{4\times3}$ define
\[
 f_{\Sigma,X}(s)=\det\begin{pmatrix}sI_{12}-A&-B\\-L^\T C&U^\T\end{pmatrix}.
\]
Its coefficients are polynomials in the entries of $\Sigma$ and $X$. Right multiplication of $X$ by $G$ multiplies $f$ by $\det G$, since it left multiplies the last three rows by $G^\T$.
\begin{lemma}\label{limit}
For every rank-three $X$, including those with singular $U$, the polynomial $f_{\Sigma_0,X}$ is nonzero and has a root with real part greater than one.
\end{lemma}
\begin{proof}
For invertible $U$, put $K^\T=LU^{-1}$. The Schur complement and \eqref{graph} yield
\[
 f_{\Sigma_0,X}=\det U\,\det(P-KN)=\det(WSX).
\]
Both outer expressions are polynomial in the entries of $X$, so equality holds also at singular $U$ by density. Since $SX$ has rank three, Lemma~\ref{root} applies to $w(SX)$. The disk in that lemma lies in $\operatorname{Re}s>1$.
\end{proof}
\begin{proof}[Proof of Theorem~\ref{main}]
Suppose there are triples $\Sigma_j\to\Sigma_0$ and real gains $K_j$ for which all closed-loop eigenvalues have real part at most one. By orthonormalizing the columns of $\binom{I_3}{K_j^\T}$ we obtain matrices $X_j$ with $X_j^\T X_j=I_3$. The polynomials $f_{\Sigma_j,X_j}$ differ from the characteristic polynomials by nonzero factors. The set of such orthonormal frames is closed and bounded, so a subsequence tends to a frame $X_*$. Its upper block need not be invertible.

By Lemma~\ref{limit}, $f_{\Sigma_0,X_*}$ has an isolated root strictly to the right of the line $\operatorname{Re}s=1$. Choose a closed disk around this root in that half-plane whose boundary contains no zeros. On the boundary the modulus of the limit polynomial has a positive minimum. Coefficient convergence implies uniform convergence there, so eventually the difference from the limit has modulus smaller than that minimum. By Rouch\'e's theorem the two polynomials have the same number of zeros in the disk, counted with multiplicity. This contradicts the choice of $K_j$. Finally the homeomorphism $(A,B,C)\mapsto(A^\T,C^\T,B^\T)$ transposes the closed loop when the gain is transposed, proving the dual assertion.
\end{proof}
\begin{corollary}
The open set may be chosen to consist entirely of controllable and observable triples.
\end{corollary}
\begin{proof}
The full-rank tests for controllability and observability are open polynomial conditions. Both hold for a diagonal matrix with distinct entries if the first input column and first output row consist of ones, by the Vandermonde determinant. The product of the two corresponding minors is therefore a nonzero polynomial, so its nonvanishing set is dense. Intersect it with $\mathcal U$.
\end{proof}
The translation is deliberately conservative. It gives a rational construction without finding the worst feedback graph. The theorem concerns a nonempty open set; the triples with Hurwitz $A$ also form a nonempty open set, stabilized by $K=0$.

\appendix
\section{Certificate data and reproducibility}\label{data}
The five blocks below are $V_0$ through $V_4$, in order. Each group of three rows is one block.
{\small
\begin{verbatim}
   11  -34   63  218  -44  -87   94
  149  -59  -68   15    8 -168  -12
 -122 -125    3  -16  -55   -2  127

  121  -32   -6   54   52  -73  -53
  -19  -31  -85 -111    1   28   12
  -27  -84   61   66  -10 -136   93

   86   70  -19   63   24   31   48
  123  -45  -84  -39    3  -69   37
   35  -80  -86   -6  -54 -110   96

 -148  -23   33   32   73   -5 -121
 -130   34   48  -63   79  -17  -66
  105  -21  105   74   12 -107  -92

  -90  162  131   52  -38  100  -28
  218   -6   25   96   15   -4   34
  -48  -96   49   56  -49  -59  -16
\end{verbatim}
}
Enumerate increasing pairs $I$ from $E$ lexicographically, and for each $I$ enumerate increasing quadruples $J$ lexicographically. Retain a pair of tuples exactly when one of the following holds:
\begin{itemize}
\item $I\cap J=\varnothing$ and $\min(I\cup J)\in I$;
\item $|I\cap J|=1$ and $\min(I\mathbin{\triangle}J)\in I$, where $\triangle$ denotes symmetric difference.
\end{itemize}
There are $7\cdot5=35$ disjoint choices and $7\binom64=105$ choices with one common index. The two types are interleaved. For example the first entry weights $R_{01,0234}= -w_{012}w_{034}+w_{013}w_{024}-w_{014}w_{023}$. Read the multipliers row by row:
{\small
\begin{verbatim}
 -397  -64  387  -97 -671  416  230 -318 -132  186
 -181  508   12 -238   50  158 -186  151 -146 -219
 -143  -91  148  148  138  374 -680  330 -275  -45
 -366 -140 -103  421  224  -22  340  204  333 -214
 -387  -37   89 -294  -37  -33 -219  438 -103  194
  -38 -249  111  318 -162 -353 -219 -176  -90 -270
  -74  176  -52 -390  296  107   62  371  139  265
  132  211  285 -140  125 -179  164 -191  138  149
  619 -644  -96   41 -602  369  254 -244  292    5
  262   95    5    5 -380 -303  105  -69  -56 -165
 -181  382 -712  -88  352 -103  167   55  120   66
  126  454  -38  410  -99 -360 -177  307  -38  275
  -74    4  -46  -64  -57 -413  524 -701  510  245
 -313 -201 -384  148  -20 -120  306  182  496  110
\end{verbatim}
}
The search varied the polynomial coefficients and a linear combination of the relations, penalizing eigenvalues below a positive threshold on $\ker D$. Rounding supplied candidate integers. Only the displayed data and the sign tests in Proposition~\ref{cert} enter the proof.

Run \texttt{python3 -B check.py} and \texttt{python3 -B audit.py} with ordinary assertions enabled. The second script evaluates all minors at the thirteen integers from $-6$ to $6$. Equality at these points implies polynomial equality since the degrees are at most twelve. It also expands the quadratic form on generic minors and checks cancellation of every monomial. Finally it eliminates from the opposite corner over the rationals and compares the determinant with the fraction-free result. Both scripts use the same input data and the Python standard library.

\section*{Statements and Declarations}
\noindent\textbf{Data and code availability.} All integer inputs appear in Appendix~\ref{data}. The two verification scripts accompany the manuscript.

\noindent\textbf{Use of artificial intelligence.} A generative language model assisted with the literature search, the design and execution of the certificate search, the mathematical arguments, the verification programs and the writing of this manuscript.


\begin{thebibliography}{9}
\bibitem{ba} Byrnes, C.I., Anderson, B.D.O.: Output feedback and generic stabilizability. SIAM J. Control Optim. \textbf{22}, 362--380 (1984). \url{https://doi.org/10.1137/0322024}
\bibitem{eg} Eremenko, A., Gabrielov, A.: Pole placement by static output feedback for generic linear systems. SIAM J. Control Optim. \textbf{41}, 303--312 (2002). \url{https://doi.org/10.1137/S0363012901391913}
\bibitem{bareiss} Bareiss, E.H.: Sylvester's identity and multistep integer-preserving Gaussian elimination. Math. Comput. \textbf{22}, 565--578 (1968). \url{https://doi.org/10.1090/S0025-5718-1968-0226829-0}
\end{thebibliography}
\end{document}